\PassOptionsToPackage{titles}{revtex4-2}

\documentclass[aps,prper,reprint,superscriptaddress,frontmatterverbose,longbibliography,floatfix]{revtex4-2}

\usepackage{graphicx}
\usepackage{textcomp} 
\usepackage{dcolumn}
\usepackage{bm}
\usepackage[utf8]{inputenc}
\usepackage{comment}
\usepackage{placeins}

\usepackage{svg}
\usepackage{booktabs}
\usepackage{tabularx}
\usepackage{xcolor}

\PassOptionsToPackage{hyphens}{url}
\usepackage{url}
\usepackage{natbib}
\usepackage[breaklinks]{hyperref}
\hypersetup{colorlinks=true,urlcolor=blue,citecolor=blue,linkcolor=blue}
\usepackage{enumitem}          
\setlist{nosep}                

  {\list{}{\leftmargin=0.3in\rightmargin=0.3in}\item[]}%
  {\endlist}

\begin{document}

\title{A hint or the solution: Cross-national patterns of AI use and perceived academic integrity in physics homework}

\author{Yossi Ben-Zion}
\email{benzioy@biu.ac.il}
\affiliation{Department of Physics, Bar-Ilan University, Ramat Gan 52900, Israel}

\author{Turhan K. Carroll}
\affiliation{Department of Workforce Education and Instructional Technology, University of Georgia, Athens, Georgia 30602, USA}

\author{David Perl-Nussbaum}
\affiliation{Department of Physics, University of Colorado Boulder, Boulder, Colorado 80309, USA}

\author{Moria Shamshian}
\affiliation{Department of Physics, Bar-Ilan University, Ramat Gan 52900, Israel}

\author{Roni Segal}
\affiliation{Department of Physics, Bar-Ilan University, Ramat Gan 52900, Israel}

\author{Colin G. West}
\affiliation{Department of Physics, University of Colorado Boulder, Boulder, Colorado 80309, USA}

\author{Noah D. Finkelstein}
\affiliation{Department of Physics, University of Colorado Boulder, Boulder, Colorado 80309, USA}

\date{\today}

\begin{abstract}
When physics students use a generative AI assistant for homework, the same tool can provide clarification or a complete solution. We surveyed physics students at Bar-Ilan University in Israel ($N = 231$) and the University of Colorado Boulder in the United States ($N = 329$) on how often they use AI for 13 kinds of homework help and how serious a violation of academic integrity they consider each use to be. Students used AI most often for explanations of concepts, checking a completed solution, and hints, and judged nearly all uses to be legitimate, rating a use as more serious the more of the work it takes over. Requesting a complete solution was the only use that half the students rated a serious violation, yet 22\% reported doing so often. In a structural equation model ($N = 435$), stricter integrity judgments predicted less frequent use ($\beta = -.266$) after controlling for GPA, gender, concern about dependence, and country. Israeli students reported more frequent use and U.S. students somewhat stricter judgments, but the two countries ranked the uses broadly similarly, and the relation between judgments and use was similar in both. How often students encountered AI errors was unrelated to their use of AI, whereas concern about dependence was associated with less use; women and students with a lower GPA reported both more errors and more concern about dependence. One result departs from the line students drew: a hint was grouped with the low-risk uses in integrity judgments, but with step-by-step guidance and complete solutions in reported use. We discuss implications for course policies, for guidance on how students ask for help, and for the design of AI tools.
\end{abstract}

\maketitle
\pagestyle{plain}
\thispagestyle{plain}

\section{Introduction}
A college student stuck on a physics problem at two in the morning can ask for a hint, or ask for the solution. A human being receiving these requests may have ethical reasons for declining in the latter case, but an AI assistant is equally responsive to either request. In such cases, it is left up to the student alone to decide which considerations, ethical and otherwise, come into play. The consequences may be significant: The relation between homework performance and course achievement has been examined extensively, with generally consistent evidence of a positive relation \cite{cooper2006does}. In university physics courses, homework grade has been found to be among the strongest in-class predictors of student outcomes early in a semester \cite{zabriskie2019using, pace2024exploring}, and the amount of problem-based practice students undertake is associated with higher course grades \cite{black2023quantifying}. The rise of AI assistance in recent years, however, has the potential to reshape these outcomes by remaking students' homework experiences. 

Because decisions about AI usage arise when students are working on homework alone, they occur precisely in the part of the course least visible to the instructor. Nevertheless, it is important (and perhaps more important than ever) for instructors to understand how students engage with homework assignments. What students do during this time appears to matter more than how long they spend. In one multiyear study in a physics course, the total time students spent working outside class was a poor predictor of their performance, while the way they used that time was a strong one \cite{stewart2012using}. Copying answers, for example, bypasses this learning process entirely, and it has been found to correlate with weaker performance on similar examination problems \cite{palazzo2010patterns}.

When a student is stuck on a homework problem, they ask for help, but there are different categories of inquiry. Students may ask for enough help to carry on alone, or for the work to be done for them. Research on help seeking has distinguished between these two approaches for decades \cite{nelson1986help}. In a meta-analysis of studies of university students, the former, termed instrumental help seeking, was found to be associated with higher grades and the latter, executive help seeking, with lower ones, and when help seeking is measured as a single variable (that is, collapsing both kinds of behavior), only a small positive association with grades remains \cite{fong2023academic}. What separates these two ways of asking, of course, is how much of the work is left for the student to do. But crucially, a generative AI assistant can be asked for either form of assistance. Even before the rise of such systems, research indicated that when help from a computer is available at any moment, students have difficulty deciding when to request it \cite{aleven2003help}. The more physics capability AI assistants develop, the more weighty these decisions become.

\subsection{AI Capabilities in Physics}

Research in physics education has carefully monitored the progress of large language model performance on physics benchmarks. An early evaluation found that ChatGPT would narrowly pass an introductory calculus-based physics course, while displaying preconceptions and errors characteristic of a beginning learner \cite{kortemeyer2023could}. Within two years, the picture reported in the literature had changed. Once models could read images, their performance on the Test of Understanding Graphs in Kinematics was found comparable to that of high school students \cite{polverini2024performance}. More recent models were found to outperform university students on the Brief Electricity and Magnetism Assessment \cite{polverini2025performance}. On concept inventories spanning mechanics, electromagnetism, optics, thermodynamics, relativity, quantum mechanics, and astronomy, they also scored above the average post-instruction score of undergraduates \cite{kortemeyer2025multilingual}. On German Physics Olympiad problems, both a general-purpose and a reasoning-optimized model were found to exceed the performance of the human participants \cite{tschisgale2025evaluating}. Finally, when a model was run through an entire physics degree, it passed the theoretical components and failed the laboratory work and the oral examination \cite{pimbblet2025can}.

Comparisons of successive model versions indicate that this improvement has continued \cite{polverini2025performance, rangkuti2026performance}. Limitations have also been reported, particularly in the interpretation of visual representations and in spatial reasoning \cite{polverini2024performance, polverini2025performance, kortemeyer2025multilingual, polverini2025multimodal} and in laboratory work \cite{kortemeyer2025multilingual, pimbblet2025can}. In one study, the model did not state the assumptions underlying its solution, and did not flag when contradictory information was introduced into the problem \cite{dunlap2025descending}.

\subsection{Students’ Use of AI}

These studies characterize what such tools can produce when tested by researchers. They say less about what students may ask of an AI model or what they might do with the responses. The instruments used in the literature cited above are largely standardized tests, concept inventories, and examinations, rather than the homework problems, even though homework is precisely the area where concerns about AI use in STEM courses may be at their peak. Additionally, previous studies have often focused on the capabilities of the AI model, rather than the capabilities and intentions of the student who prompts it. Our present study seeks to fill in the other half of the equation by characterizing the patterns of student AI use in real-world scenarios. 

A broad body of research shows the rapid growth and widespread student use of generative AI. In the United States, a survey of more than 95,000 students at 20 public research universities found that two-thirds had used AI during the 2023–2024 academic year \cite{chirikov2026generative}. In the UK, surveys of more than 1,000 undergraduates found that use rates increased from 66\% in 2024 to 95\% in 2026 \cite{stephenson2026student}. Use differs by field and is especially high in STEM disciplines \cite{chirikov2026generative, von2023artificial}. Much of this use is supportive: students report that they most often use AI to explain concepts and to clarify questions they do not understand \cite{stephenson2026student, von2023artificial}. Together, these findings point to the need for discipline-specific studies that examine student perceptions and use of AI tools with relation to disciplinary practices and learning goals.

In physics, Becker et al. \cite{becker2026pragmatic} surveyed 1,189 students at German universities and identified two types of users. Most students (70\%) were ``pragmatic users'', using AI to clarify concepts and to get started on problems, even though they were aware of its inaccuracies. The rest (30\%) were ``skeptical non-users'' who avoided AI because of over-reliance concerns. Fouad and Bentley \cite{fouad2026trust} found that 91\% of introductory physics students at a U.S. university (N=81) used AI for physics coursework, mostly for exam preparation and homework. Only 41\%, however, trusted its explanations. There remains a need for more fine-grained studies that distinguish among the specific ways students use AI in their coursework and the kinds of help they seek, and that examine how they judge the legitimacy of each practice.

An oft-discussed concern about student AI use is that it will result in a form of dependence, reducing their ability to perform essential tasks on their own (including perhaps in exam environments) \cite{turmuzi2026chatgpt, giannakos2025promise}. Of course, the practice of ``cognitive offloading''~\cite{risko2016cognitive} is not new and not inherently harmful. People draw on external resources all the time to save mental effort; this can mean freeing themselves to focus on the components they find most difficult, or can mean avoiding cognitive contact with the most challenging concepts and finishing the work without ever having had a chance to grow and learn---particularly when the task is offloaded to an assistant as powerful as a modern AI~\cite{nakamura2026augmentation}. Alas, judgments about when such assistance is beneficial and when it is harmful are often imperfectly calibrated \cite{risko2016cognitive}. What matters most perhaps is which part of the cognitive load is handed over. In this sense it is the distinction between instrumental and executive help seeking described above. With generative AI, lower effort has been found to come at a cost in depth. University students who researched a scientific question with ChatGPT reported lower cognitive load than those who used a web search engine, but gave weaker justifications for their conclusions \cite{stadler2024cognitive}. Learners who revised their writing with ChatGPT improved their essays more than learners in other support conditions, yet engaged less in monitoring and evaluating their own work and did not show greater knowledge gain or transfer, a pattern termed metacognitive laziness \cite{fan2025beware}.

Whether learning suffers depends on how the tool is used. In programming courses, students who used a language model to generate solutions to exercises covered more topics but understood each less well, whereas students who used it to ask for explanations understood more \cite{lehmann2025ai}. In a randomized classroom trial in mathematics, one group worked with a standard chat interface that would provide direct answers, and another with a version built to give hints rather than answers. Students in the first group performed better while the assistant was available and worse than the control group once it was withdrawn, while the hint-based version largely avoided this decline \cite{bastani2025generative}. In introductory physics, an AI tutor built on research-based teaching practices produced more than twice the learning gains of an active-learning class, in less time \cite{kestin2025ai}. The same technology can therefore support the student's work or replace it, depending on what it is asked to do. Students may not notice the difference: in the mathematics trial, those who lost ground did not perceive that they had learned less \cite{bastani2025generative}, and in the programming study, the benefit students attributed to the tool exceeded its actual benefit \cite{lehmann2025ai}.

A second area of concern, for instructors and students alike, is that the assistant will be wrong in its advice, and worse that the error will not be apparent. In a study where physics students were asked to judge responses of differing quality, they distinguished accurate from inaccurate ones on material they knew, but not on material they had not yet studied, where an incorrect response was rated as highly as a correct one \cite{dahlkemper2023physics}. In another study of students solving physics problems with an assistant, nearly half of the generated solutions were taken to be correct when they were not \cite{krupp2023unreflected}. The risk is not merely that a question will be left unanswered but rather, that an erroneous mental model will be adopted, potentially infecting or delaying future learning gains as well.

Not only is it important to consider how students use AI for homework practices in physics, but it is equally important to understand what actions students believe are aligned with or in violation of academic standards. Where the line falls between legitimate and unsanctioned help is not a new question in physics homework and predates the rise of assistive AI. Students do not treat academic dishonesty as a uniform concept; for example, their reasoning about homework differs from their reasoning about examinations \cite{passow2006factors}. Within homework itself, working with another student on an assignment, drawing on a worked solution, and copying an answer are not judged alike. More generally, students judge such practices less severely than their instructors do, and the gap is wider for some practices than for others \cite{brimble2005perceptions, alcalde2024faculty}. If the question was important before, surely it becomes vital now that both sanctioned and unsanctioned assistance can be acquired with equal ease. Nevertheless, institutional responses have developed unevenly as assistive AI technologies have emerged, and even within a single university there is a gap between the guidance issued centrally and the policy stated in individual courses \cite{mcdonald2025generative, ali2025analysis}. Students notice this and report that it takes effort to navigate ambiguous and unevenly enforced policies \cite{tsao2025trajectories}.

\subsection{International Comparisons}

Most of the studies cited above were conducted within a single country, and few have compared countries using a common instrument. Neither the use of these tools nor the norms surrounding them can be assumed to be uniform across countries. The volume of generative AI use differs between countries and has been found to track national income, digital infrastructure, and English proficiency \cite{liu2026earth}, and what predicts trust in these tools also varies from one country to another \cite{cvetkovic2026user}. A survey that administered a common instrument to students in Indonesia, Tajikistan, and the United States found adoption rates that differed sharply between them, with the lowest rate in the United States \cite{dushenkov2026generative}. In physics, searches and Wikipedia views for core concepts declined across countries after generative tools became widely available, but the decline was smaller in English-speaking regions \cite{ben2026search}.

Israel and the United States differ on several dimensions that likely impact student approaches to AI use. At the national level, a larger share of the working-age population used AI tools in Israel than in the United States in the second half of 2025 \cite{microsoft2026global}. Students at Israeli universities study in Hebrew, largely from English-language textbooks, and worked solutions and other online resources are less available in their language of instruction. The two institutions in this study may also differ in how they approach AI in teaching, including the rules set in individual courses and what students are told about acceptable use. Findings obtained in one country therefore need not describe students elsewhere, and comparing the two can separate what varies with the local context from what does not.

In summary, the current literature leaves several questions open. Studies of model performance describe what the tools can produce, not what students ask of them. Surveys of student use rarely distinguish among the kinds of help students request in homework, or ask how legitimate students consider each kind. Whether those judgments of legitimacy are related to what students actually do with AI in homework has not been examined, and evidence from one country cannot be assumed to hold in another. If the line between assistance and substitution matters for learning, it is worth knowing where students themselves draw that line, how often they cross it, and how these behaviors differ between countries.

\section{Research Questions}

In the context of undergraduate physics homework, this study addresses four questions in two national settings, one in Israel and one in the United States.

\begin{enumerate}
  \setlength{\itemsep}{6pt}

  \item How often do physics students turn to AI for each of a defined set of kinds of help when solving homework problems, how serious a violation of academic integrity do they consider each of those uses to be, and how do students in Israel and in the United States compare on both?

  \item How often do students encounter errors in AI responses, how concerned are they that AI use hinders their independent thinking, and how are these perceptions related to their use of AI, to their background, and to their country?

  \item Controlling for GPA, gender, perceived AI dependence, and country, to what degree do academic integrity perceptions predict frequency of AI use?

  \item Is the relationship between integrity perception and frequency of AI use moderated by country?

\end{enumerate}

\section{\label{sec:methods}Methods}

This study used a cross-sectional survey design to examine how physics students use artificial-intelligence (AI) tools when solving physics homework, and how they perceive the academic-integrity implications of those uses. The survey was administered to students in Israel and the United States in Spring 2026. It assessed how frequently students use AI for a range of uses in homework, the extent to which they regard each use as a violation of academic integrity, their experience of AI hallucinations, and their perceived dependence on AI, together with demographic and academic-background measures. In the sections that follow, we describe the participants, the instrument and its translation, the data-collection procedure, the preparation and harmonization of the data set, the measures, and the analytical strategy, including the structural models.
\subsection{Participants}
The study sample comprised the 560 students who completed the AI-use instrument, from two research universities: Bar-Ilan University in Israel (N = 231) and the University of Colorado Boulder in the United States (N = 329). Table~\ref{tab:sample} reports the breakdown by institution and course.

At Bar-Ilan University, participants came primarily from the Department of Physics (55.8\%), with smaller numbers from engineering (19.0\%), chemistry (5.6\%), and other fields (0.9\%); 43 (18.6\%) did not report a department.

At the University of Colorado Boulder, participants were enrolled in three physics courses: General Physics 1 (PHYS 1110; N = 254), Introduction to Programming and Scientific Computing (PHYS 2600; N = 37), and Introduction to Quantum Mechanics and Its Applications (PHYS 2130; N = 38). Enrollment in these courses, not declared major, defined the U.S. sample, which spanned a range of majors, predominantly engineering and the physical sciences. Major was therefore recorded as background information and not used in the analyses.

\begin{table}[!htb]
\caption{\label{tab:sample}Number of participants by institution and course}
\begin{ruledtabular}
\begin{tabular}{lcc}
 & N & \% \\
\hline
Bar-Ilan University (Israel) & 231 & 41.2 \\
University of Colorado Boulder (USA) & 329 & 58.8 \\
\quad PHYS 1110 (General Physics 1) & 254 & 45.4 \\
\quad PHYS 2600 (Intro.\ to Scientific Computing) & 37 & 6.6 \\
\quad PHYS 2130 (Intro.\ to Quantum Mechanics) & 38 & 6.8 \\
\hline
Total & 560 & 100 \\
\end{tabular}
\end{ruledtabular}
\end{table}

Table~\ref{tab:characteristics} reports participants' gender, year of study, and GPA. Non-response on these items (roughly one-fifth of the sample) reflects participants who did not complete the demographic section. Where age was reported (N = 343), the mean was 20.9 years (SD = 3.4).

\begin{table}[!htb]
\caption{\label{tab:characteristics}Participant characteristics (N = 560)}
\begin{ruledtabular}
\begin{tabular}{lcc}
 & N & \% \\
\hline
\textbf{Gender} & & \\
\quad Male & 280 & 50.0 \\
\quad Female & 152 & 27.1 \\
\quad Non-binary & 4 & 0.7 \\
\quad Prefer not to say & 17 & 3.0 \\
\quad Not reported & 107 & 19.1 \\
\hline
\textbf{Year of study} & & \\
\quad First year (Bachelor's) & 212 & 37.9 \\
\quad Second year (Bachelor's) & 151 & 27.0 \\
\quad Third year or higher & 85 & 15.2 \\
\quad Other & 7 & 1.2 \\
\quad Not reported & 105 & 18.8 \\
\hline
\textbf{GPA} & & \\
\quad A (90-100) & 174 & 31.1 \\
\quad B (80-90) & 196 & 35.0 \\
\quad C or below & 73 & 13.0 \\
\quad Not reported & 117 & 20.9 \\
\end{tabular}
\end{ruledtabular}
\begin{flushleft}\textit{Note:} ``Third year or higher'' includes fourth-year and graduate students. GPA was harmonized across the two countries; the two lowest levels are combined as ``C or below'' (see Sec.~\ref{sec:dataprep}).\end{flushleft}
\end{table}

The structural models use the 435 students who identified as male or female: gender enters the model as a predictor, and the remaining gender categories were too sparse to support stable threshold estimates. The demographic distributions of this analytic sample, by country, are presented in Table~\ref{tab:sem_demographics}.

\begin{table}[!htb]
\caption{\label{tab:sem_demographics}Demographic characteristics of the analytic sample used for structural modeling, by country ($N = 435$)}
\begin{ruledtabular}
\begin{tabular}{lccc}
 & Total & Israel & USA \\
 & ($N = 435$) & ($N = 184$) & ($N = 251$) \\
\hline
\textbf{Age} (Mean, SD) & 20.9 (3.4) & 21.9 (3.6) & 19.8 (2.8) \\
\hline
\textbf{Gender} & & & \\
\quad Male & 280 & 115 & 165 \\
\quad Female & 155 & 69 & 86 \\
\hline
\textbf{Year of study} & & & \\
\quad First year & 204 & 54 & 150 \\
\quad Second year & 143 & 82 & 61 \\
\quad Third year or higher & 81 & 48 & 33 \\
\quad Other & 7 & 0 & 7 \\
\hline
\textbf{GPA} & & & \\
\quad A (90-100) & 163 & 52 & 111 \\
\quad B (80-90) & 190 & 77 & 113 \\
\quad C or below & 69 & 44 & 25 \\
\quad Not reported & 13 & 11 & 2 \\
\end{tabular}
\end{ruledtabular}
\begin{flushleft}\textit{Note:} Age was reported by 331 students (184 in Israel, 147 in the United States).\end{flushleft}
\end{table}

The sample ($N = 435$) exceeds the 200 cases recommended as the minimum for structural equation models of this complexity \cite{kline2005principles, mccoach2013instrument}.

\subsection{Instrument}

The instrument was developed for this study; no inventory of AI uses in physics homework existed to adapt. Its items were derived from an open-ended elicitation survey of physics students at the two institutions, whose responses were coded inductively to identify common themes, yielding 13 distinct uses of AI in homework problem solving, as described in the companion paper, which demonstrates the validity of this instrument \cite{carroll2026multi}. The format of rating each use for both frequency and severity of violation follows the practice in academic-integrity research of asking students to judge the seriousness of specific behaviors \cite{passow2006factors, brimble2005perceptions}. The survey comprised four item sets and a demographic section.

\textbf{Frequency of AI use.} Under the heading ``AI-based methods,'' students were asked, ``When solving physics homework problems, how often do you use each of the following?'' and rated each of 13 uses from 1 (Never) to 5 (Almost always). The 13 uses were:
\begin{enumerate}
\item Receiving a hint for the solution
\item Conducting brainstorming about the problem
\item Receiving explanations of physics concepts needed for the solution
\item Receiving reminders of relevant formulas
\item Requesting clarification or rephrasing of the question wording
\item Requesting a complete solution to the problem (pasting the full question)
\item Receiving step-by-step guidance throughout the solution
\item Receiving help with technical mathematical steps (calculations, integrals)
\item Checking correctness of the solution
\item Receiving an explanation of the final result
\item Requesting alternative solution methods
\item Generating similar practice problems
\item Creating graphs or visualizations for illustration
\end{enumerate}

\textbf{Academic-integrity perception.} For the same 13 uses, students rated ``To what extent does each of the following constitute a violation of academic integrity when used for solving physics homework?'' from 1 (Not a violation at all) to 5 (Very serious violation).

\textbf{AI errors.} A single item asked, ``When using AI for physics problems, how often do you encounter `hallucinations' (responses that look convincing but are factually or mathematically incorrect)?'' from 1 (Never, 0\%) to 5 (Almost always, 76--100\%).

\textbf{Dependence.} A single item asked how strongly students agreed that ``using AI for homework assignments prevents me from developing deep independent thinking skills (serving as a `crutch'),'' from 1 (Strongly disagree) to 5 (Strongly agree).

\textbf{Demographics.} Department, year of study, GPA, gender, and age.

The survey was administered in the language of instruction, Hebrew at Bar-Ilan University and English at the University of Colorado Boulder, with parallel item content. The items were written in Hebrew and translated into English by two bilingual authors, and the English version was reviewed by a native English-speaking co-author; item wording was identical across the administered versions.

\subsection{Procedure and Data Collection}
The survey was administered online through the Qualtrics platform. In the United States, the questionnaire was emailed to students enrolled in the three physics courses; in Israel, it was emailed mainly to physics and engineering students. Participation was voluntary and anonymous. Data were collected between January and April 2026. The study was approved by the Bar-Ilan University ethics committee (HSIRB approval no. 0411261350).

\subsection{Data Preparation and Harmonization}\label{sec:dataprep}
Responses from the four survey implementations were combined into a single data set: the AI-use and academic-integrity blocks, the two single items, and the demographic measures. All Likert items used the same five-point coding.

Two demographic measures were recoded for the analysis. GPA, reported either as numeric grade bands or as self-described letter grades, was mapped to a common four-level scale (A or 90--100, B or 80--90, C or 70--80, and below 70). The descriptive tables combine the two lowest levels as ``C or below''; the models use the four-level score (1--4). Year of study was grouped into first year, second year, third year or higher, and other.

All analyses of AI-use frequency alone were conducted on the 560 students who completed all 13 AI-use items. Analyses involving the academic-integrity items used the 462 students who form the analytic sample of the validation study (190 in Israel and 272 in the United States); three of these U.S. students had left a single AI-use item blank and are therefore not among the 560. The structural models used the 435 of these students who identified as male or female (184 in Israel and 251 in the United States). 

\subsection{Measures}
\label{sec:measures}
\begin{figure*}[!tp]
    \centering
    \includegraphics[width=0.75\textwidth]{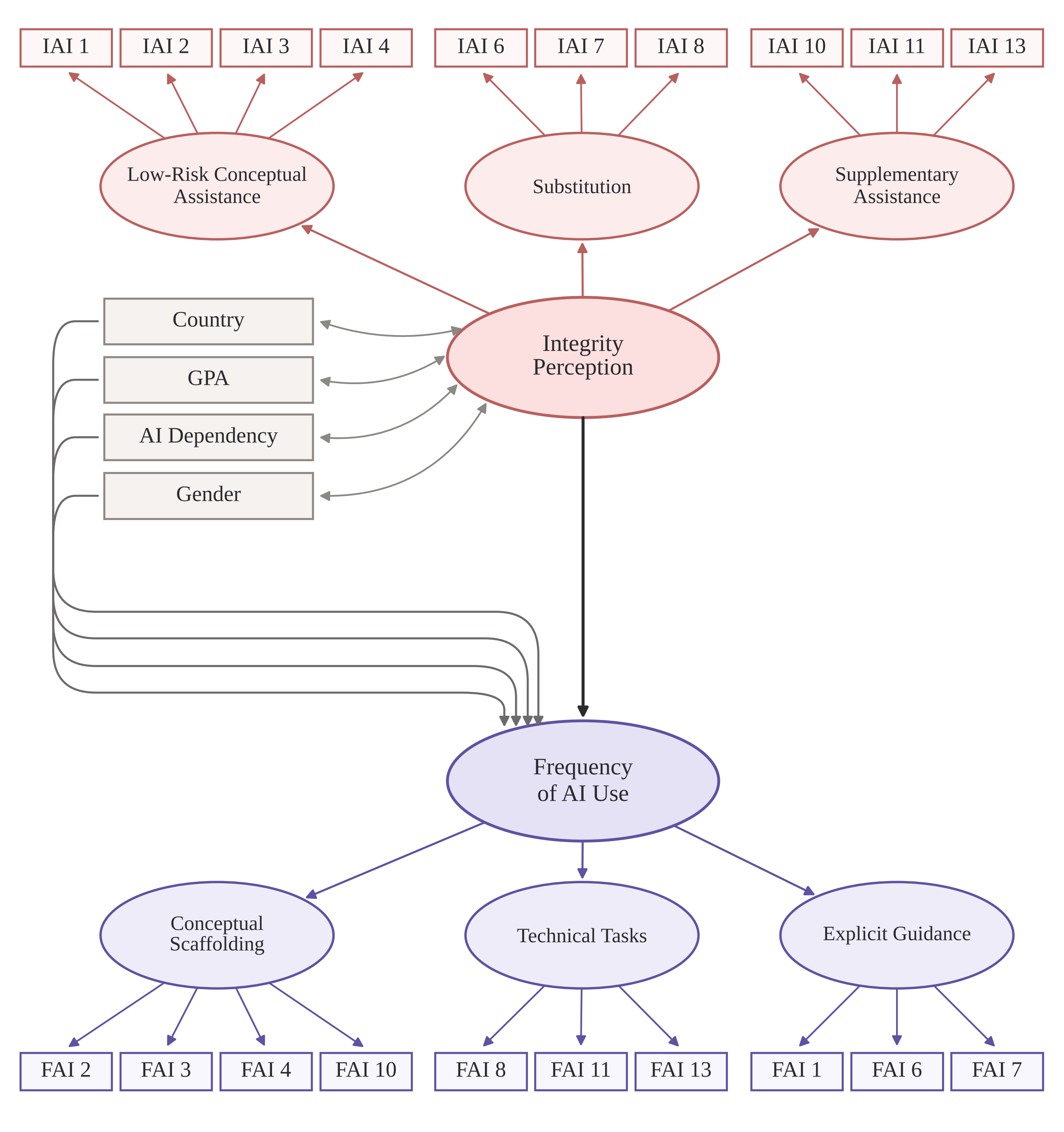}
    \caption{\textit{Note.} The model as specified, without parameter estimates. Integrity Perception and Frequency of AI Use are the second-order latent constructs; the six intermediate ellipses are their first-order factors. The upper item block belongs to the academic-integrity instrument and the lower block to the frequency instrument. Item numbers refer to positions in the original 13-item pool, which is shared by both instruments. Country (Israel = 0, United States = 1), GPA, AI Dependency, and Gender (male = 0, female = 1) are observed covariates. The curved double-headed arrows between each covariate and Integrity Perception are estimated covariances; the covariances among the four covariates were also estimated but are not drawn. Estimated coefficients are shown in Figure~\ref{fig:estimated_model}.}
    \label{fig:structural_conceptual}
\end{figure*}

\textbf{Frequency of AI use.} Behavior was measured with the Frequency of AI Use scale \cite{carroll2026multi}. The item pool began at 13 and was reduced to 10 during psychometric refinement; the retained items define three first-order factors, Conceptual Scaffolding (items 2, 3, 4, and 10), Technical Tasks (items 8, 11, and 13), and Explicit Guidance (items 1, 6, and 7), which load on a second-order Frequency of AI Use factor (Figure~\ref{fig:structural_conceptual}). In the validation study this hierarchical structure was cross-validated on an independent half-sample ($N = 230$; scaled CFI = .985, TLI = .980, RMSEA = .087, 90\% CI [.066, .109]), with reliability of $\omega = .875$ for Conceptual Scaffolding, .732 for Technical Tasks, .878 for Explicit Guidance, and .912 for the full scale. The validation study also established strong measurement invariance across the two countries, which permits the cross-national comparisons reported here; the standardized item loadings are reported there \cite{carroll2026multi}.

\textbf{Integrity perception.} Integrity perceptions were measured with the companion 10-item Integrity Perception scale \cite{carroll2026multi}. The same 10 uses group into three first-order factors, Low-Risk Conceptual Assistance (items 1, 2, 3, and 4), Substitution (items 6, 7, and 8), and Supplementary Assistance (items 10, 11, and 13), which load on a second-order Integrity Perception factor (Figure~\ref{fig:structural_conceptual}). On the independent half-sample the model yielded scaled CFI = .986, TLI = .981, RMSEA = .083, 90\% CI [.061, .105], and SRMR = .054, with reliability of $\omega = .874$ for Low-Risk Conceptual Assistance, .87 for Substitution, .763 for Supplementary Assistance, and .896 for the full scale. Cross-national invariance was established for this scale as well \cite{carroll2026multi}.

\textbf{Observed covariates.} Four observed variables were entered alongside the latent predictor: perceived AI dependence, self-reported GPA, gender (male = 0, female = 1), and country of enrollment (Israel = 0, United States = 1).

\subsection{Statistical Analysis}
Research Questions 1 and 2 were addressed descriptively. For each of the 13 uses, the mean, the standard deviation, and the percentage of responses of 4 or 5 were computed for each instrument, in the combined sample and in each country, and the full response distributions were plotted by country (Figures~\ref{fig:ai_physics_usage} and~\ref{fig:ai_physics_integrity}). Agreement between the two countries was summarized by the Spearman rank correlation and the Pearson correlation between the country means of the 13 uses. The two single items (AI errors and dependence) were related to the mean of the 13 frequency items with Pearson correlations, in the combined sample and within each country, and were modeled with proportional-odds ordinal logistic regressions adjusting for year of study, GPA, gender, country, and frequency of AI use.

All structural equation models were estimated in R 4.5.1 using the lavaan package 0.6-21. The figures were generated in Python. Because all scale indicators are five-category Likert items, they were modeled as ordered categorical variables rather than as continuous scores; treating such items as continuous can attenuate loadings and distort standard errors. The items were not parceled, so that the item-level measurement model validated in the companion paper is retained. The single-group model was therefore fit with weighted least squares with mean- and variance-adjusted test statistics (WLSMV) from the polychoric correlation and threshold matrices. The structural path was specified between the two second-order factors.

The structural model, shown in Figure~\ref{fig:structural_conceptual}, was estimated using hierarchical structural regression, where the second-order latent constructs and the four covariates were modeled together. This model addresses Research Question 3. Each factor was scaled by fixing one loading to 1: for the first-order factors, the indicators marked in Table~\ref{tab:factor_loadings} (items 3, 13, and 6 of the frequency instrument; items 1, 6, and 10 of the integrity instrument); for the second-order factors, Conceptual Scaffolding and Low-Risk Conceptual Assistance. The mean of the exogenous latent variable, Integrity Perception, was fixed to 0, and the latent predictor and the four covariates were allowed to covary freely. Two second-order residual variances, those of Explicit Guidance and Substitution, reached the boundary (Heywood cases) and were fixed to 0.01, which kept all variance estimates strictly positive.

Research Question~4 was addressed using multi-group structural equation modeling (MG-SEM) grouped by country (Israel $n = 184$; United States $n = 251$) rather than latent product indicators, which \texttt{lavaan} does not support for second-order latent variables. As in the single-group model, the indicators were treated as ordered categorical and the models were estimated with WLSMV. Building on prior research that established measurement invariance for both scales \cite{carroll2026multi}, first-order factor loadings and item thresholds were constrained to equality across groups, a prerequisite for comparing structural regression paths with ordered categorical indicators \cite{millsap2004assessing, wu2016identification, svetina2020multiple}. To test for moderation, this invariant model with structural regression paths freely estimated within each country was compared against a fully constrained model that fixed those paths to equality across groups. Models were formally evaluated using the robust scaled $\chi^2$ difference test ($\alpha = .05$) \cite{wu2016identification, svetina2020multiple}, while exogenous covariances were estimated freely within each group. Global model adequacy was evaluated against established criteria \cite{hu1999cutoff}: $\mathrm{CFI}$ and $\mathrm{TLI} \ge .95$ for good and $\ge .90$ for acceptable fit, $\mathrm{RMSEA} \le .06$ for good and $\le .08$ for acceptable fit, and $\mathrm{SRMR} \le .08$.
\section{Results}

Results are organized by research question. Research Questions 1 and 2 are addressed with descriptive statistics, correlations, and ordinal regressions; Research Questions 3 and 4 with structural equation models, preceded by preliminary descriptive and measurement-model analyses.

\subsection{Research Question 1: AI use and integrity judgments}

\subsubsection{Patterns of AI use}

\begin{figure*}[!tp]
    \centering
    \includegraphics[width=0.9\textwidth]{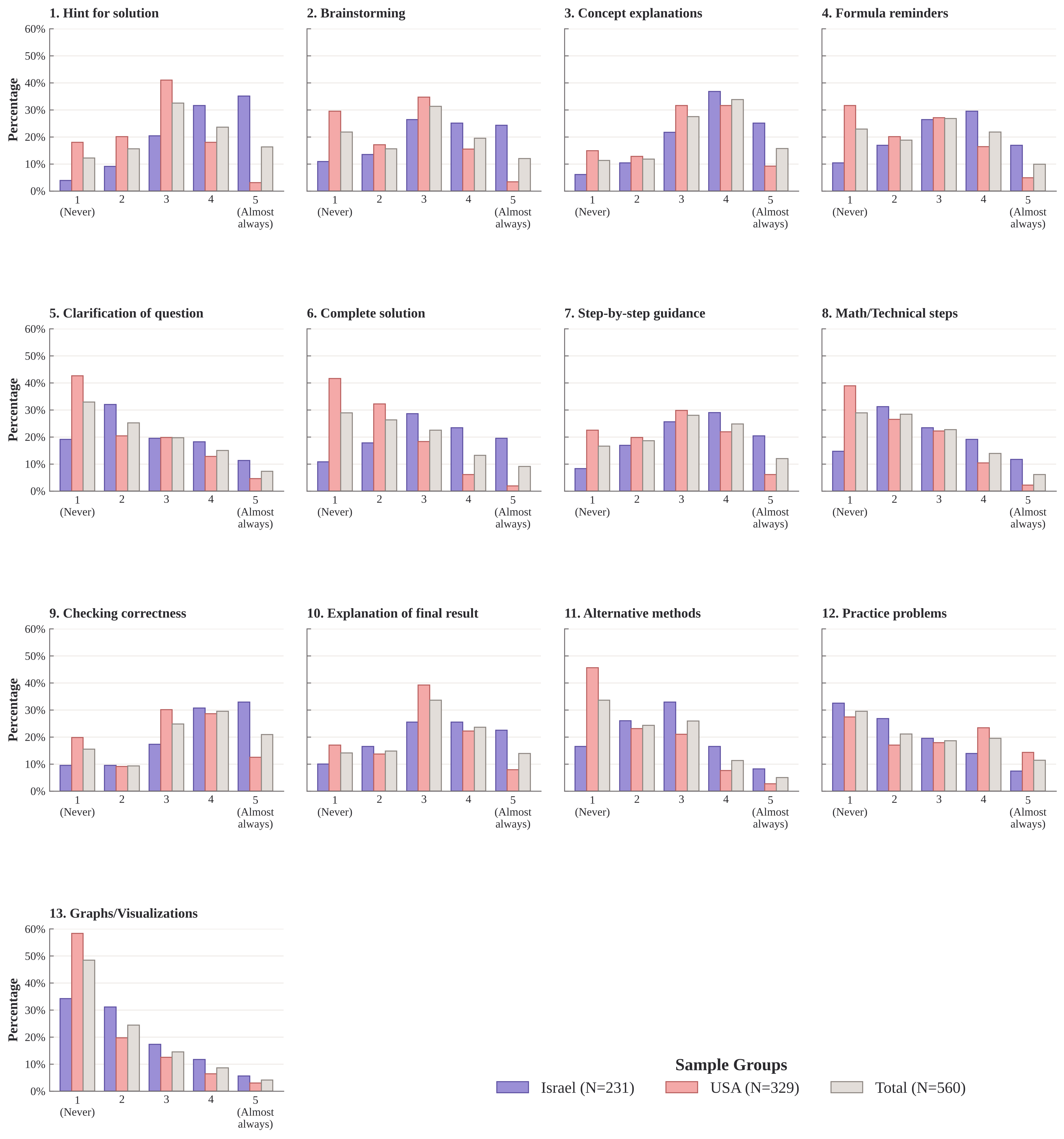}
    \caption{Distribution of responses to the 13 frequency items, for students in Israel and in the United States and for the combined sample.}
    \label{fig:ai_physics_usage}
\end{figure*}

In the combined sample, the average reported frequency of AI use across the 13 uses was 2.74 (SD = 0.88) on the five-point scale, somewhat below the midpoint. Table~\ref{tab:usage} reports, for each use, the mean frequency and the share of students who reported it often (rating 4 or 5), ranked. The most frequent reported uses were ``obtaining explanations of the relevant concepts'' and ``checking the correctness of a solution'' (both $M = 3.31$), each used often by about half the students (49\% and 50\%), followed by ``requesting a hint'' ($M = 3.16$). The least frequent were ``generating graphs or visualizations'' ($M = 1.96$), ``requesting alternative solution methods'' ($M = 2.30$), and ``asking for clarification'' ($M = 2.39$). ``Requesting a complete solution'' was relatively infrequently reported ($M = 2.47$, 22\% often). The full response distributions are shown in Figure~\ref{fig:ai_physics_usage}.

The two samples are shown separately in Table~\ref{tab:usage}. The within-country rankings of the uses were similar across the two countries, with a moderate rank correlation (Spearman $\rho = .63$), and most alike at the extremes, with concept explanations and checking correctness among the three most frequent uses in both, and graphs or visualizations the least frequent in both. The sharpest difference was for requesting a complete solution, common in Israel but among the least frequent uses in the United States. Generating practice problems was the one use more frequent in the United States.

\begin{table*}[!tp]
\caption{\label{tab:usage}Frequency of AI use for each use in homework (1 = never to 5 = almost always), ranked by the combined mean. Standard deviations are in parentheses; ``Often'' is the percentage rating 4 or 5, in the combined sample and in each country.}
\begin{ruledtabular}
\begin{tabular}{lcccccc}
Use & \multicolumn{2}{c}{Combined ($N = 560$)} & \multicolumn{2}{c}{Israel ($N = 231$)} & \multicolumn{2}{c}{USA ($N = 329$)} \\
 & $M$ ($SD$) & Often (\%) & $M$ ($SD$) & Often (\%) & $M$ ($SD$) & Often (\%) \\
\hline
Concept explanations & 3.31 (1.20) & 49 & 3.65 (1.14) & 62 & 3.07 (1.18) & 41 \\
Checking correctness$^{\dagger}$ & 3.31 (1.32) & 50 & 3.68 (1.28) & 64 & 3.05 (1.29) & 41 \\
Hint & 3.16 (1.23) & 40 & 3.85 (1.12) & 67 & 2.68 (1.06) & 21 \\
Explanation of result & 3.08 (1.23) & 38 & 3.34 (1.27) & 48 & 2.90 (1.16) & 30 \\
Step-by-step guidance & 2.97 (1.26) & 37 & 3.36 (1.21) & 49 & 2.69 (1.21) & 28 \\
Brainstorming & 2.84 (1.30) & 31 & 3.39 (1.28) & 49 & 2.46 (1.16) & 19 \\
Formula reminders & 2.77 (1.29) & 32 & 3.26 (1.22) & 46 & 2.43 (1.23) & 21 \\
Practice problems$^{\dagger}$ & 2.62 (1.38) & 31 & 2.37 (1.27) & 21 & 2.80 (1.43) & 38 \\
Complete solution & 2.47 (1.28) & 22 & 3.23 (1.26) & 43 & 1.94 (1.00) & 8 \\
Technical mathematical steps & 2.40 (1.21) & 20 & 2.82 (1.24) & 31 & 2.10 (1.10) & 12 \\
Clarification$^{\dagger}$ & 2.39 (1.28) & 22 & 2.71 (1.28) & 29 & 2.16 (1.23) & 17 \\
Alternative methods & 2.30 (1.19) & 16 & 2.74 (1.16) & 25 & 1.99 (1.10) & 10 \\
Graphs and visualizations & 1.96 (1.16) & 13 & 2.23 (1.20) & 17 & 1.76 (1.09) & 9 \\
\end{tabular}
\end{ruledtabular}
\begin{flushleft}\textit{Note:} $^{\dagger}$Not included in the validated 10-item scale (Sec.~\ref{sec:measures}); reported descriptively only.\end{flushleft}
\end{table*}

\subsubsection{\label{sec:integrity}Perceptions of academic integrity}
\begin{figure*}[!tp]
    \centering
    \includegraphics[width=0.9\textwidth]{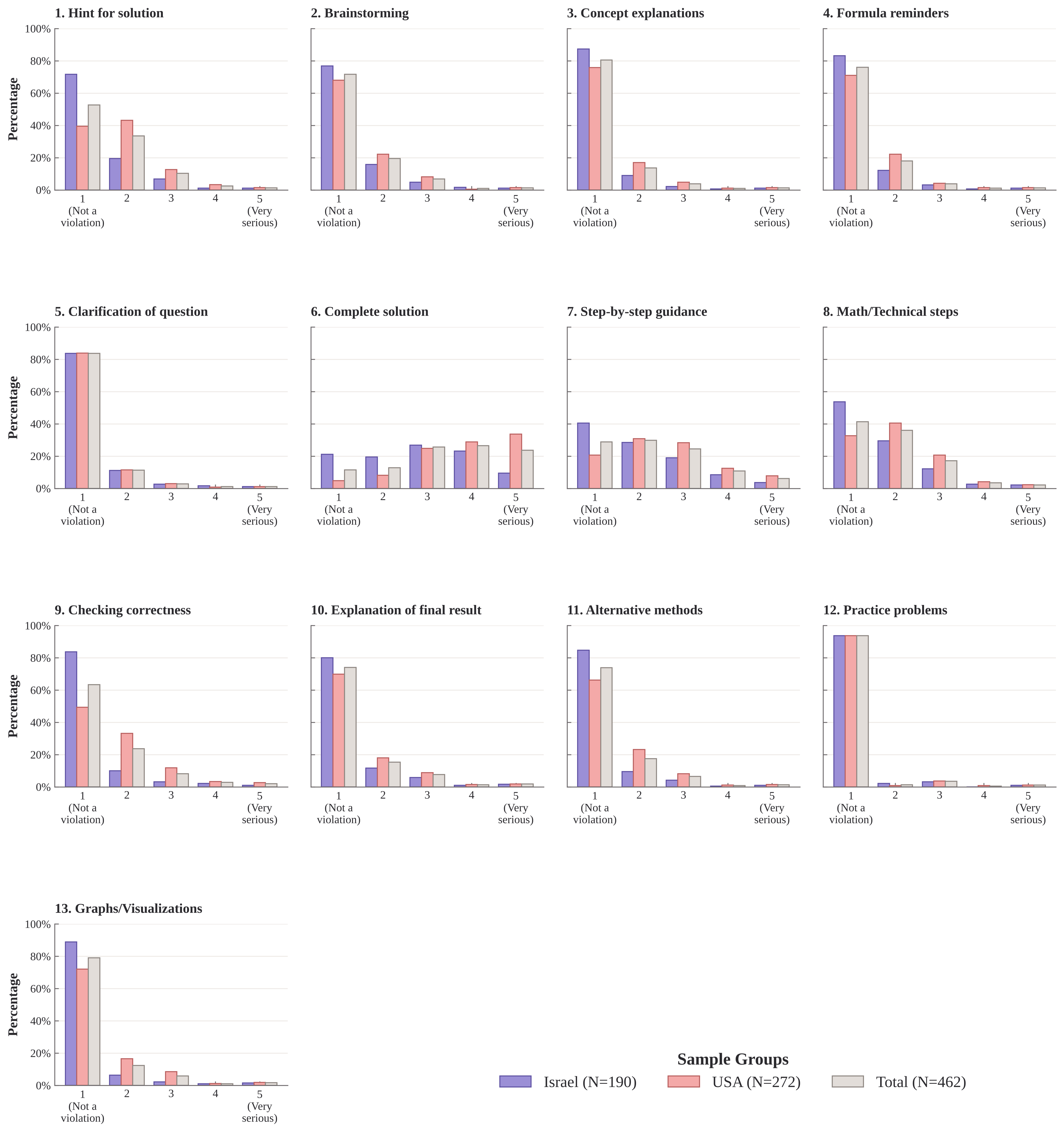}
    \caption{Distribution of responses to the 13 academic-integrity items, for students in Israel and in the United States and for the combined sample.}
    \label{fig:ai_physics_integrity}
\end{figure*}

Students regarded most AI uses as acceptable. On the five-point scale (1 = not a violation at all, 5 = a very serious violation), 11 of the 13 uses had a mean below 2, and the seven uses in the two assistance factors (Low-Risk Conceptual Assistance and Supplementary Assistance; Sec.~\ref{sec:measures}) averaged 1.40 (SD = 0.60). The main exception was requesting a complete solution, which half the students rated a serious or very serious violation ($M = 3.38$), followed at a distance by step-by-step guidance ($M = 2.35$). The Substitution uses were therefore seen as more of a violation than the assistance uses ($M = 2.54$ vs 1.40). Table~\ref{tab:integrity} reports all items, and Figure~\ref{fig:ai_physics_integrity} shows the response distributions.

The two samples held broadly similar views of which uses were violations of integrity. Their average ratings across the 13 uses were closely aligned (Pearson $r = .98$; rank correlation $\rho = .86$): both placed requesting a complete solution well above the rest, treated the other uses as acceptable, and showed the same gap between assistance and Substitution uses. Requesting a complete solution also showed the largest frequency difference between the countries (Table~\ref{tab:usage}).

\begin{table*}[!tp]
\caption{\label{tab:integrity}Perceived seriousness of each AI use as an academic-integrity violation (1 = not a violation at all to 5 = very serious violation), ranked by the combined mean. Standard deviations are in parentheses; ``Serious'' is the percentage rating 4 or 5, in the combined sample and in each country. For three uses (complete solution, hint, clarification) one U.S. respondent did not answer, so $n = 461$.}
\begin{ruledtabular}
\begin{tabular}{lcccccc}
Use & \multicolumn{2}{c}{Combined ($N = 462$)} & \multicolumn{2}{c}{Israel ($N = 190$)} & \multicolumn{2}{c}{USA ($N = 272$)} \\
 & $M$ ($SD$) & Serious (\%) & $M$ ($SD$) & Serious (\%) & $M$ ($SD$) & Serious (\%) \\
\hline
Complete solution & 3.38 (1.29) & 50 & 2.81 (1.27) & 33 & 3.78 (1.14) & 62 \\
Step-by-step guidance & 2.35 (1.18) & 17 & 2.06 (1.13) & 12 & 2.56 (1.17) & 20 \\
Technical mathematical steps & 1.89 (0.95) & 6 & 1.70 (0.93) & 5 & 2.03 (0.95) & 6 \\
Hint & 1.66 (0.85) & 4 & 1.41 (0.76) & 2 & 1.84 (0.87) & 5 \\
Checking correctness$^{\dagger}$ & 1.56 (0.90) & 5 & 1.27 (0.72) & 3 & 1.77 (0.96) & 6 \\
Explanation of result & 1.41 (0.83) & 3 & 1.33 (0.77) & 3 & 1.47 (0.86) & 3 \\
Brainstorming & 1.41 (0.76) & 2 & 1.34 (0.74) & 3 & 1.45 (0.78) & 2 \\
Alternative methods & 1.38 (0.76) & 2 & 1.24 (0.65) & 2 & 1.49 (0.81) & 3 \\
Graphs and visualizations & 1.34 (0.78) & 3 & 1.20 (0.68) & 3 & 1.44 (0.84) & 3 \\
Formula reminders & 1.34 (0.72) & 2 & 1.24 (0.64) & 2 & 1.40 (0.77) & 3 \\
Concept explanations & 1.29 (0.70) & 2 & 1.19 (0.60) & 2 & 1.36 (0.75) & 3 \\
Clarification$^{\dagger}$ & 1.25 (0.66) & 2 & 1.25 (0.68) & 3 & 1.24 (0.65) & 2 \\
Practice problems$^{\dagger}$ & 1.14 (0.59) & 2 & 1.13 (0.55) & 1 & 1.15 (0.61) & 2 \\
\end{tabular}
\end{ruledtabular}
\begin{flushleft}\textit{Note:} $^{\dagger}$Not included in the validated 10-item scale (Sec.~\ref{sec:measures}); reported descriptively only.\end{flushleft}
\end{table*}

\paragraph{Answer to Research Question 1}
Students use AI most often to obtain explanations of the relevant concepts, to check a completed solution, and to obtain a hint, and they regard almost all of these uses as legitimate. The exception is requesting a complete solution, the only use that half the students rated a serious violation, and also one of the less frequently reported. Israeli students reported more frequent use than U.S. students on nearly every use, and U.S. students judged most uses somewhat more severely; in both countries, however, the uses were ranked similarly, for frequency ($\rho = .63$) and especially for perceived seriousness ($\rho = .86$).

\subsection{Research Question 2: AI errors and dependence}
Two single items measured how often students encounter AI errors and whether they regard AI as harmful to their independent thinking. Students reported encountering hallucinations occasionally (combined $M = 2.52$, SD = 0.87; 43\% at least sometimes), at similar levels in the two countries (Israel $M = 2.67$, United States $M = 2.41$). Views on dependence leaned toward concern and were more divided: 46\% agreed that using AI prevents the development of independent thinking and 30\% disagreed (combined $M = 3.23$, SD = 1.18; Israel $M = 2.99$, United States $M = 3.39$).

How often students reported encountering errors was unrelated to how much they used AI ($r = .01$; not significant in either sample). Concern about dependence, in contrast, was negatively associated with use: students who used AI more were less likely to agree that it harms independent thinking ($r = -.30$, $p < .001$). This negative association was present in both countries (Israel $r = -.16$, $p = .03$; United States $r = -.34$, $p < .001$). The association is correlational and does not establish its direction.

Background differences appeared in both items, tested with proportional-odds ordinal logistic regressions adjusting for academic year, GPA, gender, country, and frequency of AI use. Women were more likely than men to be concerned about dependence (OR = 1.67, $p = .006$) and to report encountering errors (OR = 1.71, $p = .006$), and students with a lower GPA showed the same pattern (dependence, C or below versus A, OR = 1.94, $p = .02$; errors, OR = 2.98, $p < .001$). These directions were consistent within both countries but reached significance mainly in the larger U.S. sample; the GPA difference in reported errors was significant in both (Israel OR = 2.28, United States OR = 2.76). Country differed for dependence but not for errors: U.S. students were more likely than Israeli students to be concerned about dependence (OR = 1.63, $p = .02$), whereas the difference in reported errors was not significant (OR = 0.67, $p = .06$).

\paragraph{Answer to Research Question 2}
Students encountered AI errors occasionally and at similar rates in the two countries, and how often they did so was unrelated to how much they used AI. Concern about dependence was common, more so among U.S. students, and was associated with less frequent use in both countries. Women and students with lower GPA were more likely both to report errors and to be concerned about dependence.

\subsection{\label{sec:sem}Structural Equation Modeling (Research Questions 3 and 4)}

\subsubsection{Preliminary Analyses}

\paragraph{Descriptive Statistics}
Model-implied means, standard deviations, and correlations for all model variables are presented in Table~\ref{tab:latent_correlations} ($N = 435$). The two latent means in the table follow from the identification constraints (Integrity Perception was fixed at 0) and are not interpretable on their own. Integrity Perception was negatively related to Frequency of AI Use ($r = -.304$, $p < .001$), and perceived AI dependence was likewise negatively related to frequency of AI use ($r = -.187$, $p < .01$), in both cases in the same direction as the structural estimates reported below. The table also shows how the predictors relate to one another: Integrity Perception was positively associated with country of enrollment ($r = .266$, $p < .001$), consistent with the cross-national difference in integrity judgments reported in the companion psychometric study \cite{carroll2026multi}, and with perceived AI dependence ($r = .320$, $p < .001$), and was unrelated to gender and GPA.

\paragraph{Measurement Model}
Standardized factor loadings for all latent indicators of the model in Figure~\ref{fig:estimated_model} are reported in Table~\ref{tab:factor_loadings}. All freely estimated loadings were significant at $p < .001$. On the frequency measure, loadings ranged from .854 to .878 for Explicit Guidance, .761 to .813 for Conceptual Scaffolding, and .623 to .802 for Technical Tasks. On the integrity measure, they ranged from .843 to .876 for Low-Risk Conceptual Assistance, .793 to .867 for Substitution, and .656 to .868 for Supplementary Assistance. The weakest item, item 13 of the frequency measure (producing graphs and visualizations; $\lambda = .623$), was retained because it had passed validation in the companion paper \cite{carroll2026multi}.

Both second-order structures were strongly defined. The first-order frequency factors loaded onto second-order Frequency of AI Use at .936 (Conceptual Scaffolding), .874 (Technical Tasks), and .993 (Explicit Guidance). The first-order integrity factors loaded onto second-order Integrity Perception at .799 (Low-Risk Conceptual Assistance), .888 (Supplementary Assistance), and .993 (Substitution), so that the general integrity factor accounted for between 63.9\% and 98.6\% of the variance in its first-order factors. The measurement structure was therefore judged adequate to carry the structural regression.

\begin{table*}[!tp]
\caption{\label{tab:latent_correlations}Model-implied means, standard deviations, and correlations among the model variables ($N = 435$).}
\begin{ruledtabular}
\begin{tabular}{lcccccccc}
Variable & $M$ & $SD$ & 1 & 2 & 3 & 4 & 5 & 6 \\
\hline
1. Frequency of AI Use & $-1.667$ & $0.829$ & --- & & & & & \\
2. Integrity Perception & $0.000$ & $0.487$ & $-.304^{***}$ & --- & & & & \\
3. AI Dependency & $3.189$ & $1.174$ & $-.187^{**}$ & $.320^{***}$ & --- & & & \\
4. GPA & $3.201$ & $0.758$ & $-.254^{***}$ & $-.066$ & $-.030$ & --- & & \\
5. Gender & $0.356$ & $0.479$ & $.069$ & $-.003$ & $.110^{*}$ & $.050$ & --- & \\
6. Country & $0.577$ & $0.495$ & $-.397^{***}$ & $.266^{***}$ & $.150^{**}$ & $.230^{***}$ & $-.030$ & --- \\
\end{tabular}
\end{ruledtabular}
\begin{flushleft}\textit{Note.} Variables 1 and 2 are latent; their means are on the latent metric, with Integrity Perception fixed at 0 for identification. Gender: male = 0, female = 1. Country: Israel = 0, United States = 1. GPA was scored from 1 to 4 and perceived AI dependence from 1 to 5. $^{*}p < .05$. $^{**}p < .01$. $^{***}p < .001$.\end{flushleft}
\end{table*}

\begin{table*}[!tp]
\caption{\label{tab:factor_loadings}Measurement model standardized factor loadings and explained variance ($N = 435$).}
\begin{ruledtabular}
\begin{tabular}{lccccc}
Construct and indicators & $\lambda$ & $SE$ & $z$ & $p$ & $R^2$ \\
\hline
\textbf{Frequency of AI Use (second-order)} & & & & & \\
Conceptual Scaffolding & .936 & --- & --- & --- & .876 \\
\quad Item 3 & .808 & --- & --- & --- & .654 \\
\quad Item 10 & .799 & .033 & 30.01 & $< .001$ & .639 \\
\quad Item 2 & .813 & .033 & 30.40 & $< .001$ & .661 \\
\quad Item 4 & .761 & .029 & 32.21 & $< .001$ & .578 \\
Technical Tasks & .874 & .056 & 12.77 & $< .001$ & .763 \\
\quad Item 13 & .623 & --- & --- & --- & .389 \\
\quad Item 11 & .732 & .080 & 14.59 & $< .001$ & .535 \\
\quad Item 8 & .802 & .088 & 14.57 & $< .001$ & .643 \\
Explicit Guidance & .993 & .038 & 29.29 & $< .001$ & .986 \\
\quad Item 6 & .854 & --- & --- & --- & .729 \\
\quad Item 7 & .855 & .024 & 41.70 & $< .001$ & .732 \\
\quad Item 1 & .878 & .025 & 41.03 & $< .001$ & .771 \\
\hline
\textbf{Integrity Perception (second-order)} & & & & & \\
Low-Risk Conceptual Assistance & .799 & --- & --- & --- & .639 \\
\quad Item 1 & .863 & --- & --- & --- & .744 \\
\quad Item 2 & .861 & .041 & 24.37 & $< .001$ & .741 \\
\quad Item 3 & .876 & .041 & 24.57 & $< .001$ & .768 \\
\quad Item 4 & .843 & .041 & 24.03 & $< .001$ & .710 \\
Substitution & .993 & .074 & 16.40 & $< .001$ & .986 \\
\quad Item 6 & .840 & --- & --- & --- & .705 \\
\quad Item 7 & .867 & .040 & 26.13 & $< .001$ & .752 \\
\quad Item 8 & .793 & .041 & 22.95 & $< .001$ & .628 \\
Supplementary Assistance & .888 & .070 & 15.00 & $< .001$ & .789 \\
\quad Item 10 & .819 & --- & --- & --- & .670 \\
\quad Item 11 & .868 & .057 & 18.68 & $< .001$ & .754 \\
\quad Item 13 & .656 & .076 & 10.61 & $< .001$ & .430 \\
\end{tabular}
\end{ruledtabular}
\begin{flushleft}\textit{Note.} Loadings ($\lambda$) are completely standardized estimates with robust standard errors. Indented rows are items; unindented rows are first-order factors with their loading on the second-order factor. Dashes indicate reference indicators whose unstandardized loading was fixed to 1 for scaling, for which standard errors and test statistics are not estimated. $R^2 = 1 -$ residual variance. Item numbers refer to positions in the original 13-item pool.\end{flushleft}
\end{table*}

\subsubsection{Research Question 3}
Controlling for GPA, gender, perceived AI dependence, and country, to what degree do academic integrity perceptions predict frequency of AI use?

\paragraph{Model Fit}
The hierarchical structural model reproduced the observed covariance structure well: scaled $\chi^2(236, N = 435) = 574.49$, $p < .001$; scaled CFI = .962; scaled TLI = .955; scaled RMSEA = .057, 90\% CI [.052, .063]; SRMR = .056. All four fit indices fell within the ranges indicating good fit \cite{hu1999cutoff}. The $\chi^2$ test itself was significant, which is to be expected given its sensitivity to sample size.

\begin{figure*}[!tp]
    \centering
    \includegraphics[width=0.8\textwidth]{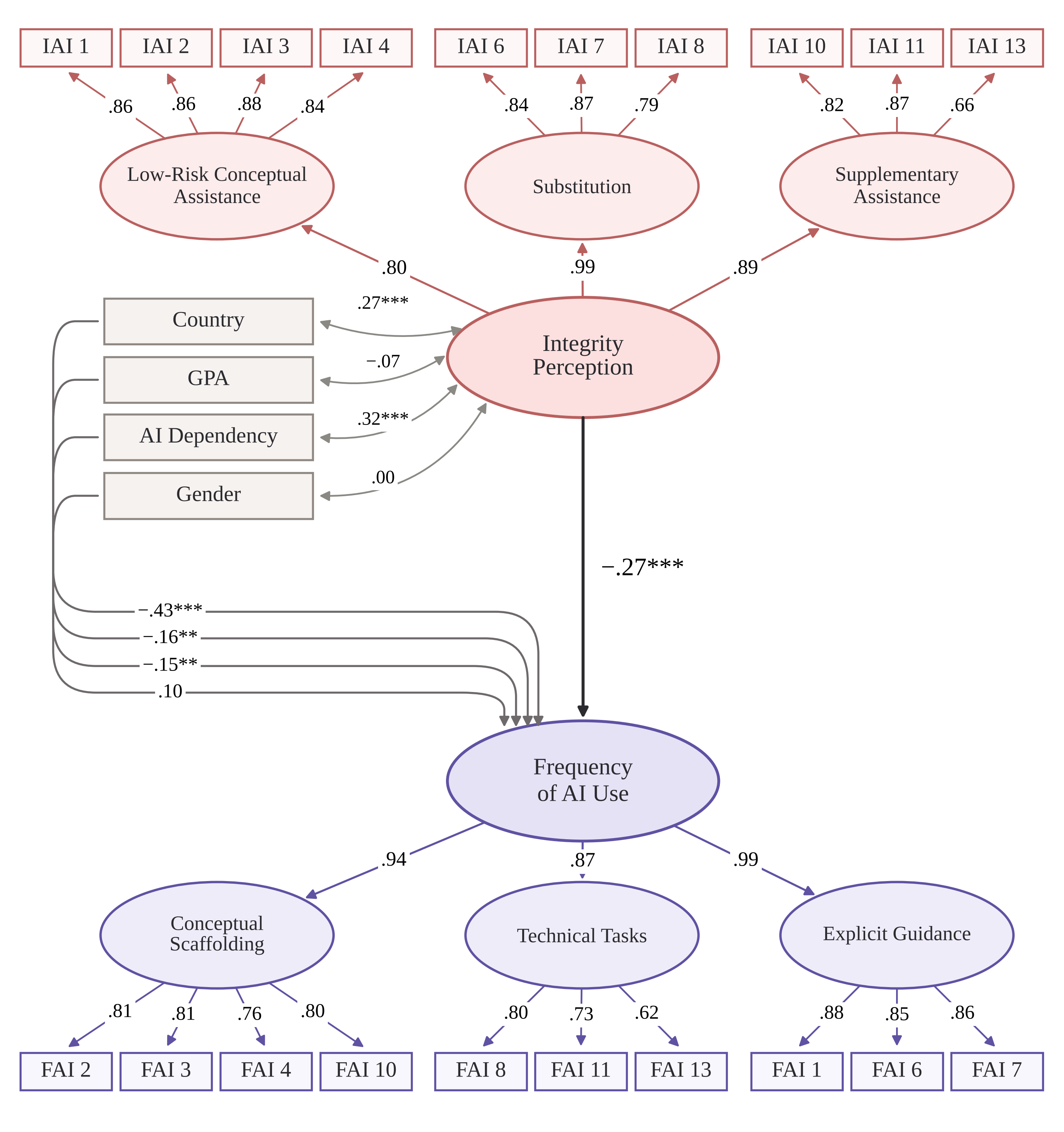}
    \caption{\textit{Note.} Standardized estimates for the model specified in Figure~\ref{fig:structural_conceptual}. Single-headed arrows are regression and loading paths; the double-headed arrows on the left are the estimated covariances between each covariate and Integrity Perception. Item numbers refer to positions in the original 13-item pool, which is shared by both instruments. $^{*}p < .05$. $^{**}p < .01$. $^{***}p < .001$. Loadings are shown without asterisks because every freely estimated loading was significant at $p < .001$.}
    \label{fig:estimated_model}
\end{figure*}

\paragraph{Effect of Integrity Perception}
Unstandardized and standardized estimates for all structural regression pathways are summarized in Table~\ref{tab:regression_pathways}. The conceptual structural model is illustrated in Figure~\ref{fig:structural_conceptual}, and the full estimated model is displayed in Figure~\ref{fig:estimated_model}. Second-order Integrity Perception significantly and negatively predicted second-order Frequency of AI Use ($b = -0.292$, $SE = 0.058$, $z = -5.02$, $\beta = -.266$, $p < .001$): with all covariates held constant, students holding stricter views of what counts as a violation reported less frequent AI use on physics homework.

\begin{table}[!htb]
\caption{\label{tab:regression_pathways}Structural regression estimates predicting Frequency of AI Use ($N = 435$).}
\begin{ruledtabular}
\begin{tabular}{lrrrrr}
Predictor & $b$ & $SE$ & $z$ & $p$ & $\beta$ \\
\hline
Integrity Perception & $-0.292$ & $0.058$ & $-5.02$ & $< .001$ & $-.266$ \\
Country & $-0.327$ & $0.046$ & $-7.13$ & $< .001$ & $-.432$ \\
GPA & $-0.119$ & $0.044$ & $-2.72$ & $.007$ & $-.157$ \\
AI Dependency & $-0.111$ & $0.035$ & $-3.20$ & $.001$ & $-.147$ \\
Gender & $0.076$ & $0.042$ & $1.81$ & $.071$ & $.101$ \\
\end{tabular}
\end{ruledtabular}
\begin{flushleft}\textit{Note.} $b$ = unstandardized coefficient; $SE$ = robust standard error; $\beta$ = completely standardized coefficient. Gender: male = 0, female = 1. Country: Israel = 0, United States = 1. $R^2 = .455$ for Frequency of AI Use.\end{flushleft}
\end{table}

\paragraph{Covariate Effects}
Country of enrollment was the largest coefficient in the model ($b = -0.327$, $SE = 0.046$, $z = -7.13$, $\beta = -.432$, $p < .001$): with Israel as the reference group, U.S. undergraduates reported less frequent AI use than their Israeli peers, net of the other predictors.

Perceived AI dependence predicted lower frequency of AI use ($b = -0.111$, $SE = 0.035$, $z = -3.20$, $\beta = -.147$, $p = .001$): students who believed that AI tools adversely affect the development of independent thinking used AI less often. GPA was likewise negatively associated with frequency of AI use ($b = -0.119$, $SE = 0.044$, $z = -2.72$, $\beta = -.157$, $p = .007$), so students with a higher GPA used generative AI less than those with a lower GPA, even after integrity perceptions were controlled. Gender was not a significant predictor of frequency of AI use ($b = 0.076$, $SE = 0.042$, $z = 1.81$, $\beta = .101$, $p = .071$).

\paragraph{Variance Explained}
Together, the latent predictor and covariates accounted for 45.5\% of the variance in the second-order Frequency of AI Use construct ($R^2 = .455$).

\paragraph{Answer to Research Question 3}
Academic integrity perceptions were a statistically significant negative predictor of frequency of AI use after controlling for country, perceived AI dependence, GPA, and gender; among the predictors, only country had a larger standardized coefficient.

\subsubsection{Research Question 4}
Is the relationship between integrity perception and frequency of AI use moderated by country?

\begin{figure}[!htbp]
    \centering
    \includegraphics[width=\columnwidth]{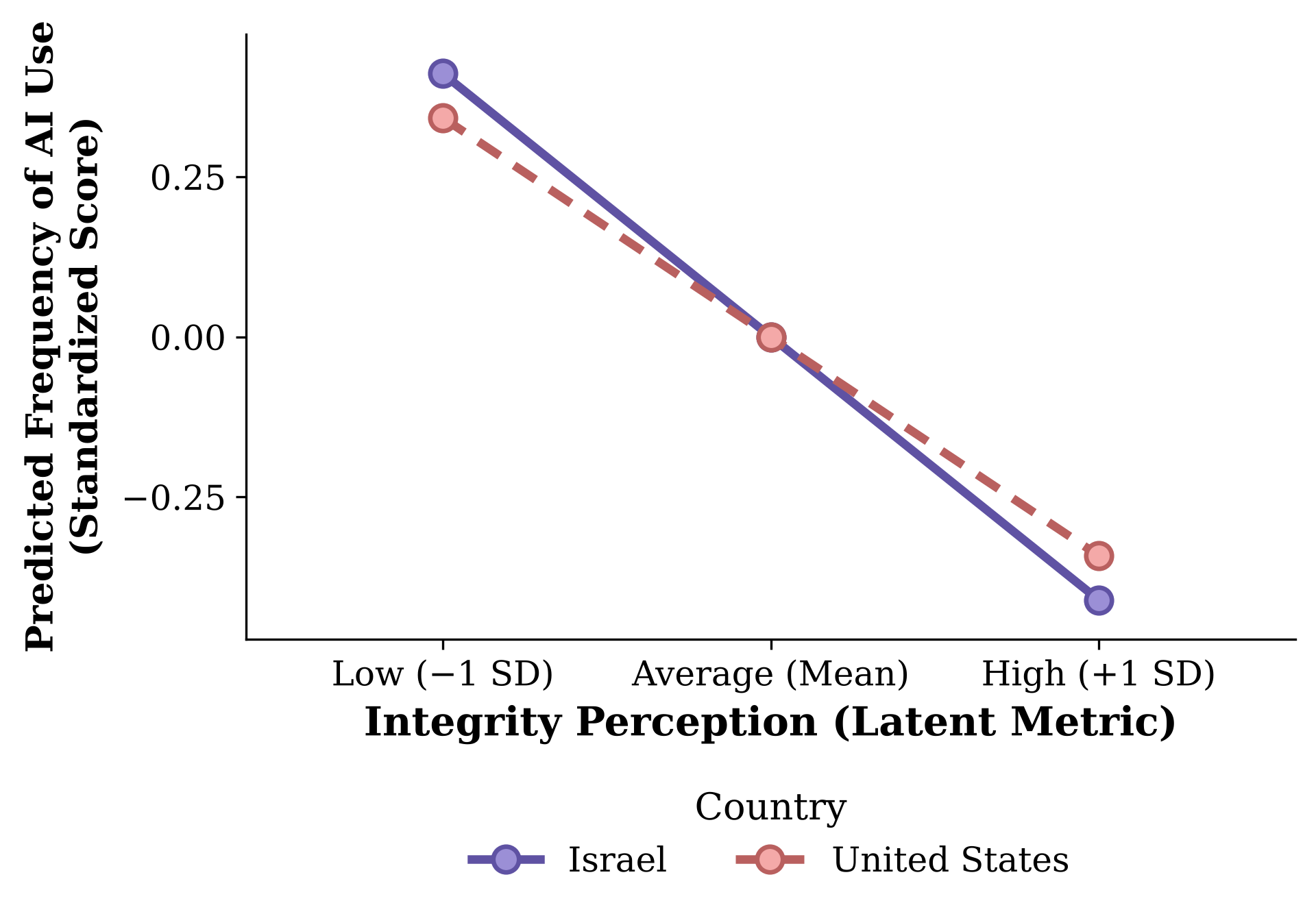}
    \caption{\textit{Note.} Model-implied simple slopes from the unconstrained multi-group model: predicted Frequency of AI Use (standardized) at low ($-1$ SD), average, and high ($+1$ SD) Integrity Perception, for Israel (solid line) and the United States (dashed line).}
    \label{fig:simple_slopes}
\end{figure}

\paragraph{Nested Multi-Group Comparison}
A multi-group SEM compared a model with the structural regression paths freely estimated within each country against a model constraining those paths to equality across countries. Imposing the equality constraints did not degrade model fit, $\Delta\chi^2(3) = 5.04$, $p = .169$, so country does not appear to moderate the structural system. The group-specific estimates from the unconstrained model (Table~\ref{tab:multigroup}) show why. In Israel ($n = 184$), higher Integrity Perception went with less frequent use ($b = -0.362$, $z = -4.93$, $\beta = -.411$, $p < .001$); in the United States ($n = 251$), the path was of similar standardized magnitude and equally significant ($b = -0.472$, $z = -4.83$, $\beta = -.342$, $p < .001$). The model-implied simple slopes in Figure~\ref{fig:simple_slopes} show two lines with nearly the same negative slope.

\begin{table}[!htb]
\caption{\label{tab:multigroup}Structural regression estimates predicting Frequency of AI Use by country, from the unconstrained multi-group model.}
\begin{ruledtabular}
\begin{tabular}{lrrrrr}
Predictor & $b$ & $SE$ & $z$ & $p$ & $\beta$ \\
\hline
\multicolumn{6}{l}{\textbf{Israel ($n = 184$)}} \\
Integrity Perception & $-0.362$ & $0.073$ & $-4.93$ & $< .001$ & $-.411$ \\
GPA & $-0.092$ & $0.073$ & $-1.26$ & $.209$ & $-.100$ \\
AI Dependency & $-0.095$ & $0.051$ & $-1.86$ & $.063$ & $-.146$ \\
Gender & $0.214$ & $0.129$ & $1.65$ & $.098$ & $.136$ \\
\hline
\multicolumn{6}{l}{\textbf{United States ($n = 251$)}} \\
Integrity Perception & $-0.472$ & $0.098$ & $-4.83$ & $< .001$ & $-.342$ \\
GPA & $-0.306$ & $0.076$ & $-4.04$ & $< .001$ & $-.269$ \\
AI Dependency & $-0.149$ & $0.048$ & $-3.11$ & $.002$ & $-.232$ \\
Gender & $0.146$ & $0.099$ & $1.48$ & $.139$ & $.093$ \\
\end{tabular}
\end{ruledtabular}
\begin{flushleft}\textit{Note.} $b$ = unstandardized coefficient; $SE$ = robust standard error; $\beta$ = completely standardized coefficient. Gender: male = 0, female = 1. Constraining the structural paths to equality across countries did not worsen fit, $\Delta\chi^2(3) = 5.04$, $p = .169$.\end{flushleft}
\end{table}

The covariate paths were less uniform, but the omnibus test indicates that these differences were not large enough to be statistically reliable, so we present them as description rather than as findings. GPA predicted frequency of AI use in the U.S. sample ($\beta = -.269$, $p < .001$) but not in the Israeli one ($\beta = -.100$, $p = .209$). Perceived AI dependence showed the same pattern, significant in the United States ($\beta = -.232$, $p = .002$) and marginal in Israel ($\beta = -.146$, $p = .063$). Gender was non-significant in both countries (Israel $\beta = .136$, $p = .098$; United States $\beta = .093$, $p = .139$).

\paragraph{Answer to Research Question 4}
Country did not moderate the structural model. The relationship between integrity perception and frequency of AI use was of closely similar magnitude in the two countries, and constraining the structural paths to equality did not worsen fit. The differences in the covariate paths, with GPA and perceived dependence more clearly associated with use in the United States, were descriptive only. Taken together with Research Question 3, the level of AI use differs between the two countries, while the association between integrity perception and use does not.

\FloatBarrier
\section{Discussion}

This study examined how often physics students use AI for different kinds of help with homework, how serious a violation of academic integrity they consider each use to be, how these judgments relate to use, how they perceive AI errors and their own dependence on AI, and whether any of these differ between students at a given institution in Israel and in the United States. We discuss the findings in that order, turn along the way to one result that does not follow the line students themselves drew, and close with implications for instruction and the limitations of the study.

\subsection{Patterns of AI use}

Students used AI most often for explanations of concepts, checking a completed solution, and hints, each reported as frequent by 40\% to 50\% of students (Table~\ref{tab:usage}). The prominence of concept explanations agrees with surveys of students across disciplines \cite{stephenson2026student, von2023artificial} and with the description of physics students who use AI to clarify concepts and to get started on problems \cite{becker2026pragmatic}. Within homework, two uses tied to problem solving, checking a solution and receiving a hint, were nearly as common. Requesting a complete solution was less frequent ($M = 2.47$). Still, a sizable fraction, 22\%, of students reported doing so often. If those solutions are copied, the cost may be considerable: copying homework answers has been associated with weaker performance on similar examination problems \cite{palazzo2010patterns}.

\subsection{Where students draw the line}

Students judged nearly all AI uses to be legitimate. Eleven of the 13 uses had a mean below 2, that is, between not a violation and a minor one, on the five-point scale, and the only use that half of the students rated a serious violation was requesting a complete solution (Sec.~\ref{sec:integrity}). Step-by-step guidance followed at a distance, and help with technical mathematical steps came third. These latter three uses make up the Substitution factor of the integrity instrument. The uses students accepted, such as a hint, an explanation of a concept, or a reminder of a formula, leave the solving to the student.

The line students draw therefore follows the distinction made in research on help seeking, between help that lets the student carry on alone and help that does the work for them \cite{nelson1986help, fong2023academic}. The judgments also formed an ordering rather than a simple division: a complete solution at one end, hints and explanations at the other, and step-by-step guidance and technical help in between. Students did not judge AI use as a single practice; they judged each use by how much of the work it takes over. The pattern of judgments was nearly the same in the two countries: the mean ratings of the 13 uses were almost perfectly correlated between the samples ($r = .98$).

Read together with the patterns of use, the uses students reported most often were among those they judged legitimate, while requesting a complete solution, which 22\% of students did often, was the use about half of the sample considered a serious violation.

\subsection{How often students cross the line}

Judgments and behavior were related. Students who rated AI uses as more serious violations reported less frequent use, after GPA, gender, concern about dependence, and country were taken into account ($\beta = -.266$, $p < .001$), and the relation was significant in each country separately. Concern about dependence showed a similar pattern: students who agreed that AI prevents them from developing independent thinking used it less ($\beta = -.147$). Students who reported higher grades also reported less frequent use ($\beta = -.157$). These associations are correlational. Students who hold stricter views may use AI less, and students who use AI heavily may come to judge that use more leniently.

\subsection{Errors and concern about dependence}

How often students encountered AI errors was not correlated with how much they used it ($r = .01$, not significant in either country): encountering errors was not associated with less use. Concern about dependence behaved differently: it was common, and students who held it used AI less.

Both perceptions differed between groups of students. Women and students with lower grades were more likely to report encountering errors and to agree that using AI prevents them from developing independent thinking, and U.S. students were more concerned about dependence than Israeli students.

\subsection{The category of `hint'}

One result does not follow the line students drew. In the integrity judgments, a hint belongs with the low-risk uses: it loaded on the same factor as brainstorming, explanations of concepts, and formula reminders, and only 4\% of students rated it a serious violation. In reported use, however, a hint belongs with a complete solution and step-by-step guidance in the Explicit Guidance factor, where it loaded as strongly as the other two items (.878, .855, and .854; Table~\ref{tab:factor_loadings}). Students who often ask for hints are therefore also those who often ask for complete solutions, even though they judge the two requests very differently. Two other uses, technical mathematical steps and an explanation of the final result, also fall in different factors in the two instruments. The hint, however, is the only case in which a use that students judged acceptable is grouped, in reported use, with the use they judged least acceptable.

The three uses in Explicit Guidance have one feature in common: each starts from the specific problem the student is working on. An explanation of a concept or a reminder of a formula can be requested without the problem at hand; a hint, a step, or a solution cannot. The frequency factors may therefore group uses by the situation in which they occur, a student stuck on a homework problem who brings it to the assistant, while the integrity judgments group the same uses by how much of the work they leave to the student. Once the problem is in the conversation, a hint and a complete solution are one request apart. The data do not show whether students who ask for a hint go on to ask for the solution, or whether the same students simply make both kinds of request. In either case, the distinction students draw when judging these uses is not the one along which their use is organized.

This result is consistent with the finding that students have difficulty deciding when to take help that is available at any moment \cite{aleven2003help}, and with the mathematics trial in which the later decline in performance was largely avoided only with an assistant built to give hints rather than answers \cite{bastani2025generative}. A general-purpose assistant does not hold the line a student intends to keep.

\subsection{Differences and similarities between the two countries}

The two countries differed mainly in degree. Israeli students reported more frequent use than U.S. students on every use except generating practice problems, and country had the largest coefficient in the structural model ($\beta = -.432$; Table~\ref{tab:regression_pathways}). The relative frequency of the uses was broadly similar ($\rho = .63$ across the 13 uses), most clearly at the extremes. The integrity judgments were ordered similarly in both countries ($\rho = .86$), with U.S. students rating most uses as somewhat more serious. The relation between integrity judgments and use did not differ between the countries: constraining the structural paths to equality did not worsen fit, and the standardized estimates were of similar size (Israel $\beta = -.411$, United States $\beta = -.342$; Table~\ref{tab:multigroup}). A non-significant difference does not establish that the two relations are equal, but the data give no indication that they differ.

The difference in degree, in both use and integrity judgments, was not uniform. The two uses with the largest difference in frequency were requesting a hint ($M = 3.85$ vs 2.68) and requesting a complete solution ($M = 3.23$ vs 1.94), both in the Explicit Guidance factor. In integrity judgments, the three uses in this factor showed the largest differences among the ten validated uses: U.S. students rated a complete solution ($M = 3.78$ vs 2.81), step-by-step guidance ($M = 2.56$ vs 2.06), and a hint ($M = 1.84$ vs 1.41) as more serious. A complete solution and a hint thus showed among the largest gaps between the countries in both frequency and judgment.

Three explanations, which are not mutually exclusive, may account for these differences. The first concerns language. Israeli students study in Hebrew, and worked solutions, videos, and forums are less available in Hebrew than in English. An assistant that answers in any language may therefore be of greater use where the language of instruction is not English. Studies of academic writing point in this direction. After ChatGPT became available, the gap in writing quality between linguistically advantaged and disadvantaged students at a U.S. university narrowed \cite{yu2024whose}, and the writing of researchers who are not native English speakers moved closer to that of native speakers \cite{lin2025chatgpt, filimonovic2026does}, most strongly for author teams from countries whose languages are most distant from English \cite{filimonovic2026does}. In physics, the decline in searches for core concepts after generative tools became available was smaller in English-speaking regions \cite{ben2026search}; Israel was not among the countries in that analysis. At the national level, however, the volume of generative AI use has been found to rise with English proficiency \cite{liu2026earth}, so the role of language is not settled. The present data are consistent with higher use across all uses where resources in the language of instruction are fewer, but they do not test this explanation.

The second possible explanation concerns the institutional context. The two institutions may differ in how they approach AI in teaching: in the rules set in individual courses, in what instructors tell students about acceptable use, and in how strictly such rules are enforced. Differences of this kind would bear most directly on requesting a complete solution, the use on which the two samples differed most in both frequency and judgment. They apply less clearly to a hint, whose difference in frequency was nearly as large. Integrity judgments also explain only part of the gap: the effect of country remained after they were taken into account.

The third concerns the samples. The U.S. sample came mostly from an introductory course and was mostly in its first year, whereas the Israeli sample was older, more advanced in its studies, and drawn from several departments (Table~\ref{tab:sem_demographics}). Differences between the samples therefore combine country with institution and course level, and the data cannot separate them. Different experience with the AI tool's reliability, in contrast, receives little support as an explanation: Israeli and U.S. students did not differ significantly in how often they reported encountering AI errors.

Taken together, the comparison separates level from structure. How much students use the assistant, and how much they allow themselves to ask of it, differed between the two settings and may depend on the local context: the language of instruction and the resources available in it, the institutional context, and the population of students. The structure was similar in both: the most and least frequent uses were largely the same, the same line was drawn between assistance and substitution, and judgments were related to use to a similar degree. A finding about the level of use in one country need not describe another, but how students judge these uses, and how those judgments relate to what they do, appears to be shared.

\subsection{Implications for instruction}

First, instructors need not begin from the assumption that students turn to AI mainly to avoid the work. Most reported uses were ones students themselves judged legitimate, about half rated a complete solution a serious violation, and nearly half agreed that AI can prevent them from developing independent thinking. The distinction instructors care about, between help that supports the student's work and help that replaces it, is one most students already draw. Discussions of AI use in a course can start from that distinction rather than introduce it. The list of uses in the present instrument offers a concrete basis for such a discussion, and for asking students where they would place each use.

Second, course rules can be stated in the terms students use. Integrity judgments were related to use, and they differed between the two institutions. Students report that navigating ambiguous and unevenly enforced policies takes effort \cite{tsao2025trajectories}, and guidance issued centrally often differs from the policy stated in individual courses \cite{mcdonald2025generative, ali2025analysis}. A course policy that states which uses are allowed, for example a hint or a check of a completed solution but not a complete solution, gives students a rule at the level at which they already make their judgments.

Third, clear judgments are not enough. The results around the category of `hint' suggest that the risk lies less in what students consider acceptable than in how students enact help-seeking behavior. Guidance can address this directly: how to ask for a hint rather than a solution, and when to stop and return to the problem. Tools can also be designed to keep the line, as in the hint-based assistant in mathematics \cite{bastani2025generative} and the AI tutor built on research-based teaching practices in introductory physics \cite{kestin2025ai}. This matters because students may not notice when the tool has done the work for them: in the studies cited in the Introduction, students who learned less did not perceive that they had \cite{bastani2025generative}, and students attributed to the tool more benefit than it provided \cite{lehmann2025ai}.

\subsection{Limitations}

The samples were drawn from one research university in each country and differ in composition, including year of study, courses, and departments (Table~\ref{tab:sem_demographics}). They do not represent the student population of either country, and the differences between them combine country with institution and course level.

All measures are self-reports. Reported frequency may differ from actual use, and the gap between the two may itself differ between countries: a use regarded as a violation in one setting may be reported less there. The survey was anonymous, which reduces this problem but may not remove it. The items also do not show what students mean by each use, for example how a ``hint'' differs from ``step-by-step guidance'' in a given conversation, or what took place in the interaction itself. Concern about dependence and the frequency of errors were each measured with a single item.

Course rules on AI use were not recorded, and students in different courses may have worked under different rules. Integrity judgments may therefore partly reflect the rules of a student's courses rather than a personal position, and the two cannot be separated in our data.

The association between integrity judgments and use is correlational. It may run in either direction, and other variables not measured here may account for part of it. Longitudinal or experimental designs are needed to establish its direction.

Finally, the study does not measure learning. It describes how students report using AI and how they judge that use, not whether the common uses help or harm their learning in physics. The data also describe a single semester, in a period in which both the tools and institutional policies are changing quickly.

\section{Conclusion}

Generative AI makes every kind of homework help equally easy to obtain, from clarifications to a complete solution. The physics students surveyed treated these requests differently. They used AI mostly for kinds of help they regarded as legitimate and judged each use by how much of the work it takes over. Those who judged AI uses more strictly, or were concerned that AI hinders their independent thinking, reported using AI less. These patterns were similar in Israel and in the United States, although the level of use differed between the two countries.

The hint is where this picture becomes less simple. Students judged a hint to be acceptable, yet in reported use it aligned with step-by-step guidance and complete solutions. The distinction students draw when judging these uses does not match the way their reported use is grouped. For instruction, this suggests that stating which uses are allowed is a useful starting point but not a sufficient one: students may also need guidance on how to ask for help that leaves the work to them, and tools can be designed to support this.

The present data are self-reports from one institution in each country, and they do not measure learning. Studies that examine the interactions themselves, follow students over time, and relate patterns of use to achievement are needed to establish whether these uses help or harm learning in physics.

\section{AI Disclosure}
During the preparation of this work the authors used Claude (Anthropic) in order to improve phrasing and language clarity. After using this tool, the authors reviewed and edited the content as needed and take full responsibility for the content of the published article.

\section{Data Availability}
The anonymized item-level survey data supporting the findings of this article, together with a codebook, are openly available at Zenodo \cite{benzion2026data}.

\begin{acknowledgments}
The authors thank the Physics Education Research group at the University of Colorado Boulder for many helpful discussions.
We also thank the students at Bar-Ilan University and the University of Colorado Boulder who took part in this study, as well as the instructors who distributed the survey in their courses.
\end{acknowledgments}

\clearpage
\bibliographystyle{ieeetr}
\bibliography{references}

\end{document}